\documentclass[11pt,a4paper]{article}
\usepackage[margin=24mm]{geometry}
\usepackage[T1]{fontenc}
\usepackage{lmodern}
\usepackage{microtype}
\usepackage{amsmath,amssymb,booktabs,graphicx,array}
\usepackage[colorlinks=true,urlcolor=blue,citecolor=blue,linkcolor=black]{hyperref}
\usepackage[margin=0.2in]{caption}
\usepackage{float}
\usepackage{enumitem}
\setlist[itemize]{topsep=2pt,itemsep=2pt}
\newcommand{\F}{\mathbb{F}_2}
\newcommand{\xor}{\mathbin{\oplus}}
\title{\vspace{-9mm}\bfseries Frustrated Pseudorandomness:\\[2pt]\large Fast Generation of Bit Sequences with Improved Statistical Properties Using Reversed-Output Galois LFSR Pairs and Sparse Stochastic Clock Perturbations}

\title{Frustrated Pseudorandomness: Fast Generation of Bit Sequences with Improved Statistical Properties Using Reversed-Output Galois LFSR Pairs and Sparse Stochastic Clock Perturbations}
\author{Mario Stip\v{c}evi\'c\\Laboratory for Photonics and Quantum Optics\\Division of Experimental Physics\\Ru\dj er Bo\v{s}kovi\'c Institute\\Zagreb, Croatia}
\date{7 December 2026}
\newif\ifjournalmethods
\journalmethodstrue
\begin{document}
\maketitle
\begin{abstract}
Random numbers are widely used in science and technology and have gained increasing importance in neural networks, AI training, and cybersecurity. Their fast, hardware-efficient, and reliable on-chip generation remains a challenge. We investigate whether sparse physical randomness can improve wide parallel pseudorandom outputs. Our architecture combines two Galois linear-feedback shift registers (LFSRs) through reversed-index XOR pairing, optionally supplemented by stochastic clock perturbations. We examine 107/109-stage and 809/811-stage pairs producing 104-bit and 800-bit output words, respectively. Direct parallel readout from single LFSRs failed almost all NIST STS tests, deterministic reversed-XOR pairing reduced these failures to 25/180 and 12/180 for the short and long generators respectively, with FFT and Maurer Universal remaining the most challenging tests. Random acceleration of one register further reduced them to 1/180 and 5/180, while for randomized clocking of both registers the two investigated generators passed all NIST tests. The investigated architecture offers hardware-efficient generation of wide pseudorandom words, with potential applications in stochastic computing. Results demonstrate improved finite-sample statistical properties without implying full-rate physical entropy generation or cryptographic security.
\end{abstract}

\section{Introduction}
A deterministic finite-state generator can produce output that is statistically convincing over substantially long, but finite, output bit sequences, without creating any new information-theoretic entropy. Rather than starting with a pseudorandom number generator (PRNG) that already passes the selected statistical battery, we deliberately study a simple but hardware lightweight generator with reproducible deficiencies and ask whether a very small amount of injected true (physical) randomness into its state evolution suppresses the detectable statistical structure.

Galois LFSRs are attractive as an experimental vehicle because their hardware is exceptionally economical: it uses only a flip-flops chain and few XOR gates while featuring a simple clock control. A conventional serial LFSR generator normally delivers one output bit per clock, from the last flip-flop in the chain. The chain lengths defines the longest possible period before repetition of bits occurs, therefore the number of flip-flops in the chain cannot be arbitrarily small. On the other hand, while its internal flip-flop outputs are all physically accessible, collecting more than one bit per clock from them leads to a strong autocorrelation and compromises the statistical properties the output bit stream. Our aim is to improve both on the quality and efficiency of a random number generating process based on LFSR. We emphasize that no claim is made regarding the cryptographic security or suitability of the LFSRs investigated here, nor are they presented as superior to modern software or cryptographic generators. Our principal aim is a hardware-efficient non-pseudorandom number generation. 

Clock-controlled LFSR constructions, including alternating-step, shrinking, and other irregularly clocked generators, have substantial prior art \cite{clockoverview,switching}. However the object of the present study is more specific: a parallel, reversed-index output network driven by a very small number of external random clock decisions in such a way that it would result in measurable statistical effects and explicit entropy bounds. 

We examine two particular implementations of this construction principle: a short 107/109\emph{i} pair providing 104 output bits per clock, and a long 809/811\emph{i} pair providing 800 output bits per clock. The two designs employ different published polynomial selections; their comparison examines robustness of the intervention rather than identifying a universal optimal clock schedule. Throughout, the \emph{i} suffix identifies index-reversed output pairing, not logical complementation.

Tabulations of maximum-period LFSR taps are given by Ward and Molteno \cite{wardmolteno}. Wider surveys of primitive polynomials over $\F$, covering degrees up to 660 and 661--1200 respectively, are reported by Rajski and Tyszer \cite{rajski} and Mrugalski \emph{et al.} \cite{mrugalski}. The particular choices used below are attributed separately in the implementation details.

\section{Generator construction and notation}\label{sec:generatorconstruction}
\subsection{Physical implementation and algebraic interpretation of an LFSR}
\label{sec:lfsr_principle}

\begin{figure}[htbp]
 \centering
 \begin{tabular}{@{}c@{\hspace{0.6em}}c@{}}
 (a) & \includegraphics[width=0.65\linewidth]{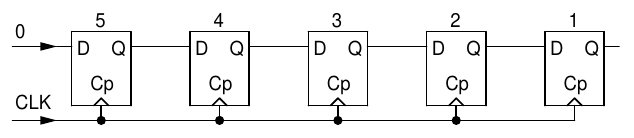}\\[0.2em]
 (b) & \includegraphics[width=0.65\linewidth]{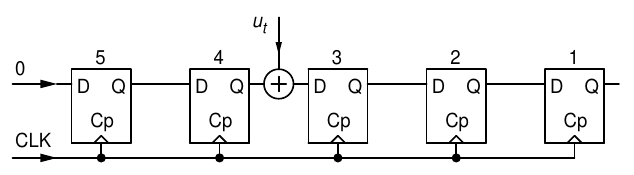}\\[0.2em]
 (c) & \includegraphics[width=0.65\linewidth]{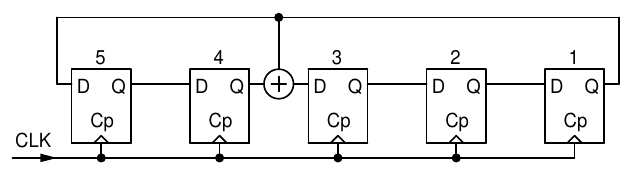}
 \end{tabular}
 \caption{Three steps in the construction of a five-bit Galois LFSR: (a) a shift register with a zero-valued input; (b) addition of an external binary signal $u_t$ at the input of flip-flop 3; (c) closing the feedback loop from flip-flop 1 to the input of flip-flop 5 and to the addition point.}
 \label{fig:lfsr_principle}
\end{figure}

The operation of a Galois linear feedback shift register (LFSR) can be understood in three steps, illustrated in Fig.~\ref{fig:lfsr_principle} for a five-bit register. Consider an $n$-bit register whose flip-flops are numbered from $n$ to 1 in the direction of data propagation. Let $a_j(t)\in\{0,1\}$ denote the state of flip-flop $n-j$ after clock cycle $t$. We represent the register state by the polynomial
\begin{equation}
 S_t(x)=\sum_{j=0}^{n-1}a_j(t)x^j.
 \label{eq:lfsr_principle_state}
\end{equation}
The coefficients are added and multiplied modulo 2. Here $x$ is a formal indeterminate rather than an electrical signal. Its successive powers identify the positions of the flip-flops, just as successive powers of a radix identify digit positions in a positional numeral system. In the example of Fig.~\ref{fig:lfsr_principle}, $n=5$, and flip-flops 5 through 1 correspond to $x^0$ through $x^4$, respectively.

\paragraph{(a) Shift register.}
At each clock cycle, the contents of the register are shifted by one position, and a zero enters the first flip-flop. In the polynomial representation this corresponds to multiplication by $x$. Because the register has only $n$ stages, the term of degree $n$ is discarded. Thus,
\begin{equation}
 S_{t+1}(x)=xS_t(x)\bmod x^n,
 \label{eq:lfsr_principle_shift}
\end{equation}
where $\bmod$ denotes the remainder of polynomial division. For example, $x^7\bmod x^5=0$.

\paragraph{(b) Addition of a binary signal.}
We now introduce an external binary signal $u_t$ at the input of the flip-flop corresponding to $x^k$. Adding this signal modulo 2 changes only the coefficient of that term:
\begin{equation}
 S_{t+1}(x)=\bigl[xS_t(x)\bmod x^n\bigr]+u_tx^k.
 \label{eq:lfsr_principle_external}
\end{equation}
In Fig.~\ref{fig:lfsr_principle}(b), $k=2$; the addition point is between flip-flops 4 and 3.

\paragraph{(c) Closing the feedback loop.}
Finally, the output of the last flip-flop, $a_{n-1}(t)$, replaces the external signal $u_t$ and is also fed directly into the first flip-flop. The resulting state is
\begin{equation}
 S_{t+1}(x)=\bigl[xS_t(x)\bmod x^n\bigr]
             +a_{n-1}(t)(x^k+1).
 \label{eq:lfsr_principle_feedback}
\end{equation}
The feedback therefore replaces the discarded term $a_{n-1}(t)x^n$ by $a_{n-1}(t)(x^k+1)$. With $P(x)=x^n+x^k+1$, we have $x^n\equiv x^k+1\pmod{P(x)}$. The same operation can therefore be expressed as
\begin{equation}
 S_{t+1}(x)=xS_t(x)\bmod P(x),\qquad
 P(x)=x^n+x^k+1.
 \label{eq:lfsr_principle_modular}
\end{equation}
For the circuit in Fig.~\ref{fig:lfsr_principle}(c), $P(x)=x^5+x^2+1$. Thus, shifting implements multiplication by $x$, while the feedback connections implement reduction modulo the characteristic polynomial. More generally, a characteristic polynomial with $w$ nonzero terms, including its leading and constant terms, requires $w-1$ feedback connections and $w-2$ two-input addition gates in this Galois realization. If the polynomial is primitive, the register, initialized in a nonzero state, cycles through all $2^n-1$ nonzero states before repeating.

The polynomial coefficients and the external signal $u_t$ take values in the Galois field $\mathrm{GF}(2)=\F=\{0,1\}$. All coefficient arithmetic is performed in this field; addition modulo 2, denoted by $\oplus$ in Fig.~\ref{fig:lfsr_principle}, is physically implemented by an exclusive-OR (XOR) gate.

\subsection{Galois LFSR: state-vector representation}
All vectors and matrices below are over the binary field $\F$ introduced above. To distinguish the lengths of the two registers introduced later, write the state of an $m$-stage register as
\begin{equation}
\mathbf a_t=(a_0(t),a_1(t),\ldots,a_{m-1}(t))^\mathsf{T}\in\F^m.
\end{equation}
In the left-shift state-indexing convention used by the simulations, define $c_0=1$, and let $c_i\in\{0,1\}$ encode feedback injection. One shift implements
\begin{align}
 a_0(t+1)&=a_{m-1}(t),\label{eq:galois_first}\\
 a_i(t+1)&=a_{i-1}(t)\xor c_i a_{m-1}(t),\quad 1\leq i<m.\label{eq:galois_other}
\end{align}
Thus $\mathbf a_{t+1}=T_A\mathbf a_t$, with a companion-form Galois transition matrix $T_A$. Its characteristic polynomial in this convention is
\begin{equation}
 p_A(x)=x^m+\sum_{i=1}^{m-1}c_i x^i+1.
\end{equation}
Primitivity depends on both the polynomial and the exact indexing convention; its independent algebraic verification should be included in the eventual reproducibility package.

\subsection{Combined state and reversed parallel readout}
For registers of lengths $m$ and $n$, concatenate their state vectors into $\mathbf s_t=(\mathbf a_t^\mathsf{T},\mathbf b_t^\mathsf{T})^\mathsf{T}\in\F^{m+n}$. With one shift per register, their deterministic transition is
\begin{equation}
 \mathbf s_{t+1}=T\mathbf s_t,\qquad T=\operatorname{diag}(T_A,T_B).
\end{equation}
For output width $W\leq\min(m,n)$, the reversed pairing is
\begin{equation}\label{eq:reversed}
 y_i(t)=a_i(t)\xor b_{W-1-i}(t),\qquad i=0,\ldots,W-1.
\end{equation}

\begin{figure}[H]
\centering
\includegraphics[width=0.71\linewidth]{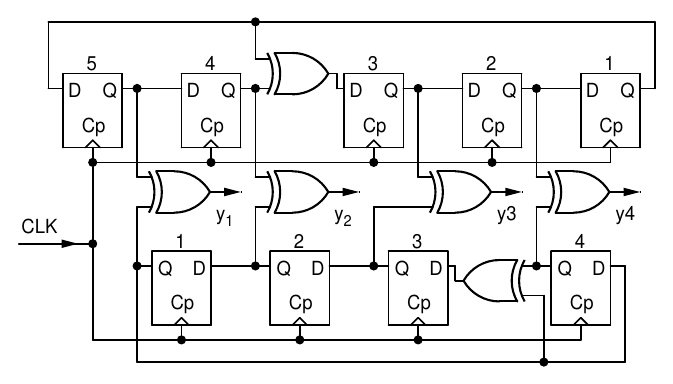}
\caption{Conceptual diagram of two mirrored Galois LFSRs, with five upper and four lower stages. The four interposed XOR gates read the $Q$ outputs of corresponding stages in reversed order, while the rightmost upper stage (labelled 1) is not sampled in the parallel readout. The clock signal is shown explicitly. Stage numbering in the diagram starts at one, unlike the zero-based indices used in the equations and simulations.}
\label{fig:mirrored-pair}
\end{figure}

Figure~\ref{fig:mirrored-pair} illustrates the reversed readout using a deliberately small example. The two shift-register chains are drawn facing opposite directions to make each output XOR gate's two $Q$ inputs immediately visible. This graphical orientation does not imply that the implemented state-transition conventions differ: both simulated Galois registers are represented by the same left-shift convention defined above. The diagram is conceptual rather than a literal wiring diagram of either tested configuration.

For maximal-period component LFSRs with coprime lengths,
the joint period under simultaneous deterministic clocking is
\begin{equation}\label{eq:joint_period}
P=\operatorname{lcm}(2^m-1,2^n-1)
 =(2^m-1)(2^n-1).
\end{equation}
This does not imply that the pair is a single primitive
$(m+n)$-bit LFSR, or that its serialized output is
statistically independent.

\subsection{Implemented parameters}
\begin{table}[htbp]
\centering\small\setlength{\tabcolsep}{4pt}
\begin{tabular}{@{}lrrrrp{64mm}@{}}\toprule
Design & $m$ & $n$ & $W$ & State bits & Feedback index sets\\\midrule
107/109\emph{i}&107&109&104&216&$A:\{0,2,63,65\}$; $B:\{0,1,6,7\}$\\
809/811\emph{i}&809&811&800&1620&$A:\{0,136,270,406,542,677\}$; $B:\{0,133,269,401,538,675\}$\\\bottomrule
\end{tabular}
\caption{Implemented left-shift Galois parameters. Feedback sets use zero-based indices $i$ in Eqs.~\eqref{eq:galois_first}--\eqref{eq:galois_other}, with $c_0=1$.}\label{tab:params}
\end{table}
For the short 107/109\emph{i} configuration, the selected Galois feedback tap sets follow the maximum-cycle tables of Ward and Molteno \cite{wardmolteno}, using the explicitly specified left-shift software indexing. The characteristic polynomials implemented are
\begin{align}
 p_A(x)&=x^{107}+x^{65}+x^{63}+x^2+1,\\
 p_B(x)&=x^{109}+x^7+x^6+x+1.
\end{align}
The 107/109\emph{i} architecture uses 216 state flip-flops and 104 output XOR gates. The 809/811\emph{i} architecture uses 1620 state flip-flops and 800 output XOR gates, in each case excluding feedback and clock-control logic. Its polynomials, as explicitly recorded in the accompanying simulation source and attributed there to Mrugalski \emph{et al.} \cite{mrugalski}, are
\begin{align}
 p_{809}(x)&=x^{809}+x^{677}+x^{542}+x^{406}+x^{270}+x^{136}+1,\\
 p_{811}(x)&=x^{811}+x^{675}+x^{538}+x^{401}+x^{269}+x^{133}+1.
\end{align}
These are seven-term polynomials, with six nonleading coefficients in the code's feedback mask. The implementation uses $y_i(t)=a_i(t)\xor b_{799-i}(t)$ for $0\leq i<800$, matching Eq.~\eqref{eq:reversed} for $W=800$. No reciprocal transformation of the cited exponent sets is applied. The program performs an irreducibility check for these prime-degree polynomials, but that check alone is not a proof of primitivity; the published polynomials' primitive status and the software convention must be documented separately for final reproducibility. The 107/109\emph{i} experiments use exactly 104 output bits, and the 809/811\emph{i} experiments exactly 800; neither is a postprocessed narrower-width experiment.

\section{The significance of reversed output indices}
\subsection{A direct repetition in aligned parallel XOR}
In an ordinary parallel XOR network let $u_i(t)=a_i(t)\xor b_i(t)$. At interior positions where neither LFSR has a feedback injection,
\begin{equation}
 u_i(t+1)=a_{i-1}(t)\xor b_{i-1}(t)=u_{i-1}(t).
\end{equation}
This is exact deterministic copying between adjacent parallel output words, not merely a weak correlation. The same issue is already present in direct parallel readout of a single Galois LFSR: away from feedback-injection positions, $a_i(t+1)=a_{i-1}(t)$. Thus, many bits of a wide output word repeat bits from the preceding observation at displaced positions. Their simultaneous availability does not make them independent pseudorandom outputs.

\subsection{Reversal removes that particular identity}
For the reversed wiring of Eq.~\eqref{eq:reversed}, away from feedback injections,
\begin{align}
 y_i(t+1)&=a_{i-1}(t)\xor b_{W-2-i}(t),\\
 y_{i-1}(t)&=a_{i-1}(t)\xor b_{W-i}(t).
\end{align}
The two expressions use different $B$-register positions, so $y_i(t+1)=y_{i-1}(t)$ is no longer an algebraic identity. Reversal places the register streams in opposing directions relative to the ordering of the observed output bits, even when both state-update routines use the same left-shift indexing. This removes one conspicuous source of inter-word repetition, but \emph{does not} make the circuit nonlinear, imply independence, or guarantee statistical-test success.\par
The practical objective is to use nearly all available flip-flop outputs for a wide parallel readout rather than extracting only one serial bit per clock. In this construction, increasing the LFSR lengths simultaneously extends their underlying periods (when maximal-period polynomials are used) and permits a wider output word. The 107/109-stage pair provides 104 simultaneous output bits from 216 state flip-flops, while the 809/811-stage pair provides 800 from 1620. The output XOR network and clock-control logic incur additional hardware cost. Statistical suitability of the wide serialized output is assessed experimentally below; parallel-channel independence is not established by those tests.

For deterministic observation of a fixed linear state evolution, every output component obeys a linear recurrence annihilated by a polynomial dividing $\operatorname{lcm}(p_A,p_B)$. Interleaving $W$ components gives a loose serial linear-complexity bound $L_{\mathrm{serial}}\leq W(m+n)$: 22\,464 for 107/109\emph{i} and 1\,296\,000 for 809/811\emph{i}. It is only an upper bound; an exact Berlekamp--Massey analysis has not yet been performed. An equivalent characterization as a decimated or rearranged linear generator is an open theoretical question, not a result assumed here.

\section{Sparse stochastic clock perturbations}
Let $r_t$ be a clock-control bit consumed between successive output observations. The reversed output matrix $C$ remains fixed in all modes; only the number of internal shifts changes. The tested modes are defined in Table~\ref{tab:modes}.
\begin{table}[htbp]\centering
\begin{tabular}{@{}lccc@{}}\toprule Mode & A shifts & B shifts & Control bits per word\\\midrule
A1/B1 & 1&1&0\\
A2/B1R & 2&$1+r_t$&1\\
A1R/B1R & $1+r_{A,t}$&$1+r_{B,t}$&2\\\bottomrule\end{tabular}
\caption{Clocking conventions used in this study. Random decisions are per output word, not per output bit.}
\label{tab:modes}
\end{table}

For the one-control-bit mode we have:
\begin{equation}\label{eq:clock}
 \mathbf s_{t+1}=T_t\mathbf s_t,\qquad T_t=\operatorname{diag}(T_A^2,T_B^{1+r_t}).
\end{equation}
For the two-control-bit mode, $T_t=\operatorname{diag}(T_A^{1+r_{A,t}},T_B^{1+r_{B,t}})$. Conditional on a specified control sequence, each evolution remains linear in the initial state. With changing controls it is no longer one fixed autonomous linear transition independent of the control sequence.

In the experiments reported here, random clock decisions are read from a home-made physical random flip-flop-based quantum random number generator (QRNG) arrangement described in Ref. \cite{stipcevic2016}, here using FOMU FPGA for logic and data transfer to a PC computer. The physical bits are consumed in stream order: one bit per word in A2/B1R, and two consecutive bits per word (one for each register) in A1R/B1R. The deterministic A1/B1 mode consumes no QRNG data. Historical software-MT19937 tests are not included in the experimental comparisons.

\section{Entropy bound and meaning of statistical improvement}
For a sequence of $T$ observed $W$-bit words, each determined by an initial state $S_0$ and external control decisions $R_1,\ldots,R_T$, the data-processing inequality yields
\begin{equation}
 H(Y_1,\ldots,Y_T)\leq H(S_0)+\sum_{t=1}^T H(R_t).
\end{equation}
With a fixed known initial state and at most $k$ new ideal independent control bits per word, the asymptotic physical entropy supply per output bit is bounded by
\begin{equation}\label{eq:bound}
 h_{\mathrm{out}}\leq \frac{k}{W}.
\end{equation}
Here, \(H(Y_1,\ldots,Y_T)\) denotes the joint Shannon entropy of the complete output sequence, accounting for all statistical dependencies among its bits. The quantities \(H(S_0)\) and \(H(R_t)\) denote the Shannon entropies of the initial register state and the clock-control variables, respectively. All entropies are measured in bits. For $W=104$, the one- and two-bit bounds are $1/104\simeq0.009615$ and $2/104\simeq0.019231$. For $W=800$, the analogous limits are $1/800=0.00125$ and $2/800=0.0025$ bits per output bit. These are upper limits, not experimentally established rates or lower guarantees. The quantity $k/W$ bounds the rate at which new physical entropy enters the much wider deterministic output, even when the observed output passes the full finite-sample test battery. Passing a statistical test does not alter this fact.

For a stationary binary process, finite-word entropies $H_\ell=H(Z_1,\ldots,Z_\ell)$ and the limiting entropy rate $h_\infty=\lim_{\ell\to\infty}H_\ell/\ell$ describe different levels of dependence.However, even very small bit bias and autocorrelations, or near-maximal finite-word Shannon entropy, do not establish the limiting entropy rate, nor does passing the NIST Statistical Test Suite guarantee resistance to cryptanalytic attacks \cite{nist}.

\ifjournalmethods
\section{Materials and Methods}
\subsection{Physical random-bit source and USB acquisition}
The clock-control data were obtained from the same hardware quantum random-bit generator (QRNG) for both LFSR architectures. Random-bit generation and processing were implemented on a Fomu (FPGA Tomu) USB development board \cite{fomu}, incorporating a Lattice iCE40UP5K FPGA. The FPGA also implements USB communication with the host computer, without requiring a separate USB interface chip. Random numbers from the QRNG are captured by our Python program which emulates the LFSR circuitry and outputs generated data into a file for further statistical analysis by the latest NIST Statistical Test Suite version 2.1.2 \cite{nist}.  The generator was operated at output rates up to 6 Mbit/s.

For each stochastic LFSR experiment, the required physical control bytes were acquired before output-file generation. Consecutive physical bits were consumed once, in stream order (least-significant bit first within each acquired byte). The A2/B1R mode consumed one physical bit per output word; A1R/B1R consumed two consecutive bits, one for each register. Both modes drew from one QRNG stream, not from separately sampled streams. The deterministic A1/B1 mode consumed no external random bits. Six separate billion-bit captures of the QRNG stream were tested directly as controls, without LFSR processing.

\subsection{Generator configurations and sample preparation}
The short generator employed the 107/109\emph{i} Galois-LFSR pair with 104 output bits per observation; the long generator employed the 809/811\emph{i} pair with 800 bits per observation. Their implemented feedback polynomials and the reversed readout rule are specified in Section~\ref{sec:generatorconstruction} and Table~\ref{tab:params}; their three tested clocking modes are defined in Table~\ref{tab:modes}. The implementations was done in Python.

For direct parallel-readout controls, a single 109-stage Galois LFSR was sampled at 104 state bits per observation, and a single 811-stage Galois LFSR at 800 state bits per observation. Both used the same register feedback and output-bit ordering as the corresponding B registers in the paired implementations, but without an XOR network or stochastic clock perturbations. Six one-billion-bit files were generated for each control: one from the all-ones initial state and five from randomly selected nonzero initial states, using the operating-system entropy source through Python's \texttt{secrets} module only for initialization. The subsequent state evolution was deterministic.

Each generated file contained exactly $10^9$ serialized output bits (125,000,000 bytes), without padding between output words. The outputs were emitted most-significant bit first within each word. After initialization, the first 2180 clock observations for the short pair and 16220 for the long pair were discarded before writing the file; these discarded observations consumed physical clock decisions in stochastic modes. The physical-control runs used nonzero all-one initial register states and fresh captured control data for each run. Deterministic runs included different nonzero initial states, with the specified all-one initial state among the tested conditions. All output files were analyzed without postselection.

\subsection{Statistical tests and reporting}
The NIST Statistical Test Suite (STS) \cite{nist} was applied to 1000 subsequences of $10^6$ bits per billion-bit file. For each of the 15 reported test categories, the results record both second-level criteria: uniformity of first-level $P$-values and the proportion of eligible subsequences passing. There are consequently 30 reported criteria per file. For categories in which all 1000 subsequences were eligible, the reported pass-proportion threshold was 980/1000; Random Excursions categories had varying eligible subsequence counts and corresponding thresholds. Both second-level criteria were counted, including uniformity failures in rows whose first-level proportion satisfied the threshold.

Six files were evaluated for each operating mode and paired architecture, twelve single-register control files were evaluated, and six additional direct QRNG control files were tested, for 54 billion-bit files in total. The purpose of repeated runs was to establish that results were not accidental favorable outcomes of a single run. Every run, including failed criteria, is included in the summary tables. Separately, elementary bit-bias and serial-correlation estimates were used as descriptive checks, not as proofs of entropy rate or cryptographic security.
\fi

\section{Results}
\subsection{Direct parallel readout of single LFSRs}
The control experiment directly serializes 104 outputs from a single 109-stage Galois LFSR or 800 outputs from a single 811-stage register, with one deterministic shift between output words. Six billion-bit files were tested per configuration, including one all-ones initialization and five independent random nonzero initial states. Every file from the 109-stage control fails 26 of 30 second-level NIST criteria, for 156/180 failures overall. The 811-stage control fails 22 criteria in five runs and 23 in one, for 133/180 failures. Neither configuration produces a complete pass in any run. The FFT first-level pass proportion is 0/1000 for all twelve files; Maurer Universal likewise fails in all twelve. Table~\ref{tab:singlecontrol} reports these two categories and the total failures by file. These control measurements demonstrate that the direct use of nearly all state bits in a single conventional Galois LFSR yields severe defects under the tested serial readout, despite long component-register periods. The data do not establish that alternative parallel LFSR generation schemes are necessarily deficient.

\begin{table}[htbp]\centering\small\setlength{\tabcolsep}{6pt}
\begin{tabular}{@{}rrrrr@{}}\toprule
LFSR & Run & Failed/30 & FFT passes & Universal passes\\\midrule
109 & 0 & 26 & 0 & 0 \\
109 & 1 & 26 & 0 & 0 \\
109 & 2 & 26 & 0 & 0 \\
109 & 3 & 26 & 0 & 0 \\
109 & 4 & 26 & 0 & 0 \\
109 & 5 & 26 & 0 & 0 \\
\midrule
811 & 0 & 22 & 0 & 308 \\
811 & 1 & 22 & 0 & 319 \\
811 & 2 & 22 & 0 & 324 \\
811 & 3 & 22 & 0 & 295 \\
811 & 4 & 23 & 0 & 319 \\
811 & 5 & 22 & 0 & 307 \\
\bottomrule\end{tabular}
\caption{Single-LFSR parallel-readout controls, six independent one-billion-bit files per configuration. FFT and Maurer Universal entries give passing subsequence counts out of 1000 (required: 980); both categories have reported uniformity $P=0.000000$ in every run. The failure count is out of 30 second-level criteria per file.}\label{tab:singlecontrol}
\end{table}

\subsection{Summary across both architectures}
Table~\ref{tab:summaryphysical} summarizes all 54 billion-bit files, including the twelve single-LFSR controls. In the 107/109\emph{i} architecture, deterministic A1/B1 clocking fails 25 aggregate criteria across six files, typically in the FFT and Maurer Universal pass-proportion criteria; one run also shows a Runs pass-proportion failure. Random clock perturbation sharply reduces these systematic failures. The A2/B1R setting fails one Maurer Universal Test proportion criterion (977 passing sequences versus the required 980) across six files; A1R/B1R passes every aggregate criterion. In the 809/811\emph{i} architecture, deterministic A1/B1 clocking gives 12 failed criteria, all regarding  FFT. The A2/B1R mode retains five failed criteria, whereas A1R/B1R passes all 180. All six standalone QRNG files also pass all 180 aggregate criteria.

\begin{table}[htbp]\centering\footnotesize\setlength{\tabcolsep}{3.5pt}
\begin{tabular}{@{}llrrrr@{}}\toprule
Source & Mode & Control bits/word & Full passes & Failures & Total\\\midrule
QRNG alone & --- & --- & 6/6 & 0 & 180\\\midrule
Single 109 & Direct & 0 & 0/6 & 156 & 180\\
Single 811 & Direct & 0 & 0/6 & 133 & 180\\\midrule
107/109\emph{i} & A1/B1 & 0 & 0/6 & 25 & 180\\
107/109\emph{i} & A2/B1R & 1 & 5/6 & 1 & 180\\
107/109\emph{i} & A1R/B1R & 2 & 6/6 & 0 & 180\\\midrule
809/811\emph{i} & A1/B1 & 0 & 0/6 & 12 & 180\\
809/811\emph{i} & A2/B1R & 1 & 2/6 & 5 & 180\\
809/811\emph{i} & A1R/B1R & 2 & 6/6 & 0 & 180\\\midrule
\bottomrule\end{tabular}
\caption{Complete NIST STS summary for physical-clock experiments. Each of six files per mode contains $10^9$ bits. Each file has 30 second-level criteria: uniformity and proportion in each of 15 test categories. Single-register rows are direct parallel-readout controls, while the QRNG row reports the physical-source control.}\label{tab:summaryphysical}
\end{table}

The A2/B2 deterministic mode was not tested separately
because it corresponds to taking every second output word
of A1/B1. Since the joint period $P$ in
Eq.~\eqref{eq:joint_period} is odd, this decimation
preserves the full period. Moreover,
$Y_{2t+1}=Y_{2(t+(P+1)/2)}$, with indices taken modulo $P$.
Thus, A1/B1 interleaves two cyclically shifted realizations
of A2/B2, suggesting comparable statistical properties,
although this does not constitute a formal guarantee.

\subsection{Short generator: 107/109\emph{i}, 104-bit output}
Table~\ref{tab:shortphysical} gives the individual FFT and Maurer Universal Test results for each of the 18 measured files. In the deterministic operation, FFT yields 943--957 passing sequences per thousand and Maurer Universal 931--951; both fail the second-level uniformity and proportion criteria in all six runs. Under two independent physical clock-control bits per output word, both categories pass in all six runs.

\begin{table}[htbp]\centering\footnotesize\setlength{\tabcolsep}{4pt}
\begin{tabular}{@{}llrrrrr@{}}\toprule
Mode & Run & Failed/30 & FFT $P$ & FFT passes & Universal $P$ & U passes\\\midrule
A1/B1 & 0 & 4 & 0.000000 & 950 & 0.000000 & 938\\
 & 1 & 4 & 0.000000 & 953 & 0.000000 & 931\\
 & 2 & 4 & 0.000000 & 943 & 0.000000 & 949\\
 & 3 & 4 & 0.000000 & 945 & 0.000000 & 934\\
 & 4 & 5 & 0.000000 & 957 & 0.000000 & 951\\
 & 5 & 4 & 0.000000 & 944 & 0.000000 & 946\\
\midrule
A2/B1R & 0 & 0 & 0.946308 & 992 & 0.886162 & 985\\
 & 1 & 0 & 0.010165 & 985 & 0.713641 & 985\\
 & 2 & 0 & 0.993493 & 992 & 0.144504 & 992\\
 & 3 & 0 & 0.278461 & 985 & 0.166260 & 987\\
 & 4 & 1 & 0.060112 & 986 & 0.326749 & 977\\
 & 5 & 0 & 0.339271 & 989 & 0.206629 & 983\\
\midrule
A1R/B1R & 0 & 0 & 0.837781 & 986 & 0.072964 & 983\\
 & 1 & 0 & 0.179584 & 988 & 0.465415 & 992\\
 & 2 & 0 & 0.082010 & 990 & 0.347257 & 990\\
 & 3 & 0 & 0.538182 & 989 & 0.010237 & 992\\
 & 4 & 0 & 0.001046 & 990 & 0.053286 & 987\\
 & 5 & 0 & 0.048404 & 992 & 0.122325 & 983\\
\bottomrule
\end{tabular}
\caption{Short 107/109\emph{i} ($W=104$). Six one-billion-bit files per clocking mode. FFT and Maurer Universal entries give second-level uniformity $P$ and counts passing out of 1000; required passing counts are shown in the text.}\label{tab:shortphysical}
\end{table}
\subsection{Long generator: 809/811\emph{i}, 800-bit output}
Table~\ref{tab:longphysical} lists test results of the corresponding 18 runs. The deterministic FFT proportion is only 38--63 per thousand, even though Maurer Universal Test passes. One-bit clock perturbation improves FFT dramatically, but three runs fail its proportion criterion, and two more FFT uniformity checks fail. The two-bit A1R/B1R mode passes FFT and Maurer Universal Test in all six files; the remaining NIST categories likewise pass.

\begin{table}[!h]\centering\footnotesize\setlength{\tabcolsep}{4pt}
\begin{tabular}{@{}llrrrrr@{}}\toprule
Mode & Run & Failed/30 & FFT $P$ & FFT passes & Universal $P$ & U passes\\\midrule
A1/B1 & 0 & 2 & 0.000000 & 49 & 0.747898 & 992\\
 & 1 & 2 & 0.000000 & 42 & 0.431754 & 986\\
 & 2 & 2 & 0.000000 & 63 & 0.357000 & 987\\
 & 3 & 2 & 0.000000 & 38 & 0.674543 & 985\\
 & 4 & 2 & 0.000000 & 52 & 0.056069 & 986\\
 & 5 & 2 & 0.000000 & 49 & 0.579021 & 988\\
\midrule
A2/B1R & 0 & 1 & 0.000092 & 984 & 0.308561 & 985\\
 & 1 & 2 & 0.000022 & 973 & 0.870856 & 989\\
 & 2 & 0 & 0.000728 & 981 & 0.006241 & 983\\
 & 3 & 0 & 0.002677 & 981 & 0.002137 & 992\\
 & 4 & 1 & 0.002758 & 971 & 0.169044 & 989\\
 & 5 & 1 & 0.108791 & 978 & 0.589341 & 983\\
\midrule
A1R/B1R & 0 & 0 & 0.693142 & 981 & 0.420827 & 992\\
 & 1 & 0 & 0.446556 & 985 & 0.012740 & 993\\
 & 2 & 0 & 0.024028 & 987 & 0.926487 & 987\\
 & 3 & 0 & 0.344048 & 986 & 0.402962 & 991\\
 & 4 & 0 & 0.697257 & 990 & 0.901959 & 984\\
 & 5 & 0 & 0.455937 & 988 & 0.001783 & 984\\
\bottomrule
\end{tabular}
\caption{Long 809/811\emph{i} ($W=800$). Six one-billion-bit files per clocking mode. FFT and Maurer Universal entries give second-level uniformity $P$ and counts passing out of 1000; required passing counts are shown in the text.}\label{tab:longphysical}
\end{table}
\subsection{Direct QRNG control}
The unprocessed physical QRNG stream was separately tested in six one-billion-bit samples (Table~\ref{tab:qrng}). Its complete battery passes in all six cases. These tests establish a useful statistical reference for the injected physical bits.

\begin{table}[!h]\centering\small
\begin{tabular}{@{}lrrrrr@{}}\toprule
Run & Failed/30 & FFT $P$ & FFT passes & Universal $P$ & U passes\\\midrule
0 & 0 & 0.151190 & 992 & 0.900569 & 990\\
1 & 0 & 0.225998 & 984 & 0.928857 & 992\\
2 & 0 & 0.259616 & 980 & 0.390721 & 989\\
3 & 0 & 0.703417 & 987 & 0.825505 & 987\\
4 & 0 & 0.858002 & 986 & 0.144504 & 984\\
5 & 0 & 0.699313 & 994 & 0.672470 & 984\\
\bottomrule\end{tabular}
\caption{Standalone QRNG stream, six billion-bit samples analyzed without LFSR processing. Each run passed all 30 second-level NIST criteria.}\label{tab:qrng}
\end{table}
\section{Discussion}
\subsection{Clock strategy and reproducibility}
The direct single-LFSR controls establish the severity of statistical defects associated with serializing wide slices of an ordinarily clocked state register: 156/180 failures for 109 stages and 133/180 for 811 stages. Reversed-index combination of two deterministically clocked LFSRs markedly reduces these failures, although important residual deficiencies remain. Sparse, physically random perturbation of the paired LFSR state evolution suppresses further detectable statistical defects across both tested architectures. Under deterministic A1/B1 clocking, strong FFT defects recur across all six runs; Maurer Universal also systematically fails for the short pair. The fact that every A1R/B1R run meets the stated battery criteria is more informative than a single favorable output file. In contrast, A2/B1R is markedly improved but not equally robust across architectures. This difference should not be attributed uniquely to register length because the two implementations also differ in feedback polynomials and output widths. Its mathematical mechanism remains open.

\subsection{Statistical quality and entropy supply}
A physically random control bit does not confer one bit of genuine entropy on every output bit. With fixed initial state and $k$ new control bits per $W$-bit word, the asymptotic physical entropy contribution is bounded above by $k/W$, regardless of the statistical appearance of the output. The bounds are $2/104\approx0.01923$ and $2/800=0.0025$ bits per output bit for the successful A1R/B1R configurations. Consequently, the observed NIST outcomes should be understood as a transformation of \emph{finite-sample statistical properties}, not proof of cryptographic unpredictability or full-rate quantum entropy. The independent physical QRNG passes the same tests. Although NIST STS alone cannot certify quantum entropy or establish a conditional min-entropy bound \cite{nist}, the quantum origin of randomness in photon emission and detection is well established \cite{wayne2009,stipcevic2016,keshavarzian2023}.

\subsection{Possible parallel applications and limitations}
Passing the NIST STS tests on the serialized output provides substantial evidence of improved statistical properties, suggesting that the parallel outputs may be suitable for a broad range of applications. While irregularly clocked LFSR constructions have been studied previously \textbackslash{}cite\{clockoverview,switching\}, the distinctive feature investigated here is the combination of reversed parallel XOR readout and sparse physical-randomness-controlled clock perturbations.

\section{Conclusions}
We experimentally investigated two reversed-output Galois-LFSR pairs driven by a hardware QRNG, alongside direct parallel-readout controls from single LFSRs. A total of 54 runs, each producing a file of $10^9$ bits, were analyzed: six runs for each of three clocking modes and two register pairs, six for each single-register control, and six for standalone QRNG. Direct parallel readout from single-LFSR 109-stage and 811-stage registers fails 156/180 and 133/180 second-level NIST STS criteria, respectively. The reversed-XOR deterministic LFSR pair generators (short 107/109\emph{i}) and 12/180 (long 809/811\emph{i}) fail 25 out of total 180 criteria. Sparse random clock perturbation of one LFSR in a pair reduces the failures to 1/180 and 5/180, respectively; independent perturbation of both registers eliminates all observed failures in the 180 criteria evaluated for each architecture. The construction exploits nearly all register-stage outputs in parallel: the 216 and 1620 flip-flop pairs produce 104-bit and 800-bit words per observation, respectively. These experiments support the central proposal of a
hardware-efficient generator with substantially improved statistics even in deterministic operation, further enhanced by a small supply of physical randomness. The architecture also offers potential for graceful degradation, retaining deterministic operation if the physical randomness source fails. It does not imply the creation of 104 or 800 bits of entropy per cycle, nor guarantee security or independent parallel outputs. The measured outcome depends on the clocking strategy and register lengths, and its general mathematical explanation remains a subject of future study.

\section*{Reproducibility}
The results summarized here were obtained from the complete NIST STS reports of six independent one-billion-bit runs per configuration, including direct-QRNG controls. No results were excluded because of a failed test. The complete test reports and supporting experimental data are retained and may be made available upon reasonable request. They may also be deposited in public repositories in the future. The source codes are not publicly available.

\end{document}